\documentclass{aastex62}

\usepackage{lineno}

\usepackage{multirow}

\received{January 1, 2018}
\revised{January 7, 2018}
\accepted{\today}

\submitjournal{ApJ}

\shorttitle{Tilt Angles of SGs and the Amplitude of the Next SC}
\shortauthors{Gao}

\begin{document}

\title{Tilt Angles of Sunspot Groups in Different Latitude Bands and the Amplitude of the Next Solar Cycle}

\correspondingauthor{P. X. Gao}
\email{gaopengxin@ynao.ac.cn}

\author{P. X. Gao}
\affil{Yunnan Observatories, Chinese Academy of Sciences, Kunming 650216, People's Republic of China}
\affil{Yunnan Key Laboratory of the Solar Physics and Space Science, Kunming 650216, People's Republic of China}

\begin{abstract}
In Babcock-Leighton and Parker's dynamo models, the tilt angle of sunspot group (SG) and the turbulence in the solar convection zone (one widely accepted generation mechanism responsible for the scatter of the tilt angles of SGs around the mean) respectively are thought to represent the source of the poloidal field, which serves as seed field for the toroidal field forming SGs during the next solar cycle (SC). We analyse the sunspot data from the Kodaikanal observatory to investigate the relationships of the mean tilt angles and the tilt-angle scatters (the standard deviations of the tilt angles) in different latitude bands with the amplitude of the next/same SC. The two main findings of our analysis are as follows. (1) The mean tilt angle at low latitudes ($\leq 10^\circ$) has a significant positive correlation with the amplitude of the next SC, however the mean tilt angle at high latitudes ($> 20^\circ$) shows a significant anticorrelation with the amplitude of the next SC. (2) The tilt-angle scatter at low latitudes exhibits a significant anticorrelation with the amplitude of the next SC, while the tilt-angle scatter at high latitudes has a significant positive correlation with the amplitude of the same SC. These findings suggest that the tilt angles of SGs in different latitude bands play different roles in regulating SC variability.
\end{abstract}

\keywords{Solar cycle (1487) --- Sunspot groups (1651) --- Solar dynamo (2001)}

\section{Introduction} \label{sec:intro}

The cyclic regeneration of the magnetic field can be considered as a temporal sequence of the form
\begin{equation}
P \rightarrow T \rightarrow P \rightarrow T \rightarrow P \rightarrow T \rightarrow P,
\end{equation}
where $P$ and $T$ refer to the poloidal magnetic field and the toroidal magnetic field, respectively.
The correlation between the polar field at solar minimum, \textbf{which corresponds to the poloidal component of the magnetic field}, and the amplitude of the next solar cycle (SC) is statistically significant \citep{schatten78,schatten05,svalgaard05,wang05,jiang07,cameron10,munoz13,bhowmik18}.
It is widely accepted that the active region originates from the toroidal magnetic field.
Thus, the conversion of the toroidal magnetic field to the poloidal magnetic field should play a crucial role in regulating SC variability.

Presently there are two influential schools of thoughts on the mechanism of the conversion from the toroidal magnetic field to the poloidal magnetic field. The first one started with \cite{parker55}.
In this mechanism, \textbf{turbulence is a physical phenomenon that produces helical structures in the plasma flow field in the solar convection zone, which further twist the toroidal field to generate the poloidal field.}
Observations show that the sunspot group (SG) generally consists of the leading and following sunspots and the line connecting them usually tilts with respect to the equatorial line.
It is now generally recognized that the Coriolis force acting on a toroidally oriented flux tube as it rises buoyantly from the base of the convective envelope to the solar surface could lead to a tilted tube which \textbf{is} the origin of a tilted SG structure \citep{wang91,dsilva93,fisher00}.
\textbf{The tilt angles of SGs show a large scatter around the mean, which is caused primarily by the convective turbulent buffeting on the rising flux tube \citep{howard91,longcope96,weber11}.
This should be the theoretical reason why the scatter in the tilt angle imparts uncertainty in the poloidal field generation at the end of the cycle, which controls the amplitude of the following cycle.
Based on the observational data, the tilt-angle scatter during the declining phase shows a significant anticorrelation with the amplitude of the next SC \citep{gao24}.}
It must be pointed out that SGs generally emerge at low latitudes during the declining phase.

The second school of thought considered that the decay and dispersal of tilted SG can contribute to the poloidal field \citep{babcock61,leighton69}.
In Babcock-Leighton dynamo model, the tilt angle of SG implies a non-zero projection along the N-S direction and represents the poloidal field source.
It is generally believed that the SG with large tilt angle can contribute more to the poloidal field \citep{baumann04,jiang14b,charbonneau20,biswas23}.
In general, the leading sunspots of the SGs in the southern or northern hemisphere have the same polarity and the polarity of the leading sunspots in the northern hemisphere is opposite to that in the southern hemisphere during a SC (Hale's polarity law). For a given SG, the latitude of the leading sunspots is mostly lower than that of the following sunspots. When tilted SGs at low latitudes decay, the polarities of the leading sunspots from the southern and northern hemispheres get efficiently cancelled across the equator, the polarities of the following sunspots are mostly carried toward the poles to produce the poloidal field \citep{charbonneau23,biswas23}.
On the other hand, when SGs at high latitudes decay, the polarities of the leading and following sunspots are largely advected together toward the pole and cancel there.
Due to poor cross-equatorial cancellation, SGs at high latitudes contribute less to the poloidal field \citep{jiang14a,biswas23}.
Numerical simulations also suggest that the contribution of the SG to the poloidal field decreases with increasing latitude \citep{jiang14a,jiang15,petrovay20}.

The tilt angle generally increases with the increase of latitude, which is known as Joy's law \citep{hale19}. The Babcock-Leighton mechanism of poloidal field generation depends on the tilt angles of SGs, while the scatter of the tilt angles around Joy's law or the mean
(considered to be due to the turbulent nature of the solar convection zone) introduces a randomness in the poloidal field generation process and should be a primary source of irregularities in the SC \citep{jiang07,jiang14a,karak17,lemerle17,biswas23}.

The magnetic flux is transported from the active latitude to the pole, taking about 2 to 3 years \citep{jiang14a,bhowmik23}.
Thus, the tilt-angle scatter/the mean tilt angle can affect the strength of the poloidal field at solar minimum, which exhibits a significant correlation with the amplitude of the next SC \citep{schatten78,schatten05,svalgaard05,wang05,jiang07,cameron10,munoz13}.
To better understand the mechanism of the conversion from the toroidal magnetic field to the poloidal magnetic field, we investigate the relationships of the mean tilt angles and the tilt-angle scatters in different latitude bands with the amplitude of the next/same SC.

\textbf{The paper is organized as follows. In Section 2, we provide the basic description of the data source used in this study. Section 3 presents the results.
A concluding discussion is given in Section 4.}

\section{Data} \label{sec:floats}

In this study, we analyze the longest available data of SG tilt angles, which are derived from the white-light observations obtained at the Kodaikanal (KK) observatory from 1906 to 1987, covering the whole scope of SCs 15 to 21 \footnote{ftp://ftp.ngdc.noaa.gov/STP/space-weather/solar-data/solar-features/sunspot-regions/Kodaikanal\_Tilt/}.
The tilt angle, varying from $-90^\circ$ to $90^\circ$, is determined from the geometrical positions of the leading and following sunspots in the KK database.
The method can be summarized as follows \citep{howard84,howard91,sivaraman93}. (1) Group the sunspots using a technique based simply on proximity: a sunspot was included in a given SG if it lays within a box, $3^\circ$ in latitude and $5^\circ$ in longitude centered at another sunspot in the SG. (2) Distinguish between the leading and following sunspots of the SG: the leading (following) sunspots of the SG is defined as the portion to the east (west) of the area-weighted centroid of the SG. (3) Define the tilt angle of the SG by the following formula:
\begin{equation}
\tan \alpha = \bigtriangleup \lambda / ( \cos \lambda \times \bigtriangleup l ),
\end{equation}
where $\alpha$ and $\lambda$ are the tilt angle and the area-weighted latitude of the SG, $\bigtriangleup \lambda$ and $\bigtriangleup l$ are the differences in latitudes and central meridian distances between the area-weighted centroids of the leading and following sunspots of the SG. To ensure the reliability and validity of our results, the SG events, that their tilt angles are 0 and their distances between the leading and following sunspots are larger than $16^\circ$, are removed from the KK database following what \cite{dasiespuig10} and \cite{gao24} did.

\begin{figure*}
   \centering
   \includegraphics[bb=75 365 540 700, width=0.5\hsize]{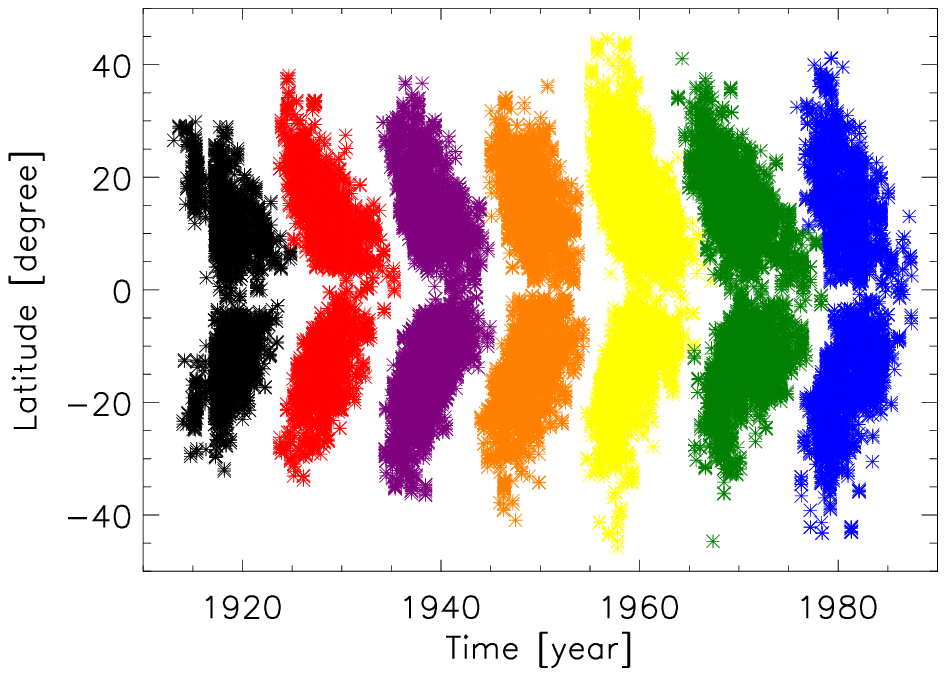}
      \caption{Time-latitude diagram of SGs from SCs 15 to 21 shown in black, red, purple, orange, yellow, green, and blue, respectively.}
         \label{FigVibStab}
   \end{figure*}

Around the minimum between a given SC and the next SC, the SGs belonging to the two SCs all can emerge: the SGs emerging near the equator belong to the previous SC and the SGs emerging at higher latitudes belong to the next SC (Figure 1). According to Hale's polarity law, the polarity of the leading sunspots in the previous SC is opposite to that in the next SC in a given hemisphere. For SGs belonging to the previous and next SCs, the tilt angles and the tilt-angle scatter represent the source of the opposite-polarity polar field in Babcock-Leighton and Parker's dynamo models.
Thus, we use the separation criterion of \cite{li01}, which is based on the works of \cite{wilson87}, \cite{harvey92}, and \cite{wilson96}, to separate SGs into SGs belonging to SCs 15 to 21 shown in different colors in Figure 1.

\begin{figure*}
   \centering
   \includegraphics[bb=65 160 530 775, width=0.5\hsize]{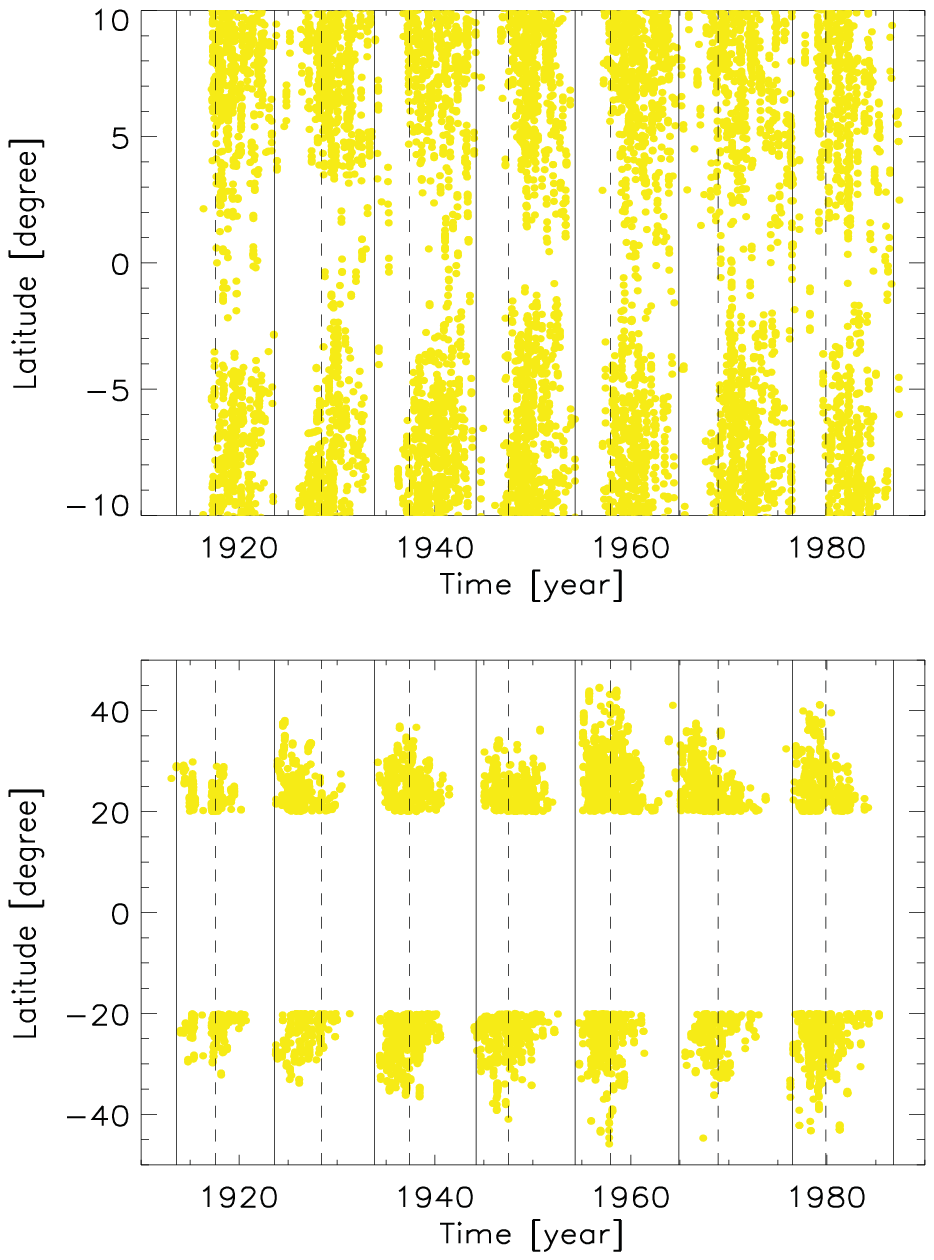}
      \caption{Time-latitude diagram of SGs at low (top panel) and high (bottom panel) latitudes from SCs 15 to 21. The vertical dashed (solid) lines indicate the maximum (minimum) times of SCs taken from NGDC. }
         \label{FigVibStab}
   \end{figure*}

Numerical simulations of Babcock-Leighton dynamo model show that the SGs observed in the latitude band $0^\circ-10^\circ$ can have a significant impact on the evolution of the poloidal field, while the contribution of the SGs at latitudes above $20^\circ$ to the poloidal field is nearly negligible \citep{jiang14a,jiang15,petrovay20}. From SCs 15 to 21, the number of SGs within the latitude band $0^\circ-10^\circ$ during the declining phases (after the time of solar maximum taken from the National Geophysical Data Center (NGDC) \footnote{ftp://ftp.ngdc.noaa.gov/STP/space-weather/solar-data/solar-indices/sunspot-numbers/cycle-data/}) is 6619, which is about 90\% of that (7390) during the whole extent of SCs in the KK database (Figure 2).
\textbf{The tilt-angle scatter during the declining phase is significantly anticorrelated with the amplitude of the next SC \citep{gao24}.}
Therefore, in this study, the SGs observed in the latitude band $0^\circ-10^\circ$ are regarded as SGs at low latitudes, and those at latitudes above $20^\circ$, SGs at high latitudes.
During a given SC, the amplitude is represented by the largest smoothed monthly mean number of sunspots, which can also be freely downloaded from the NGDC website. The standard deviation of tilt angles (a statistical measure of the dispersion or spread of a group of tilt-angle data) represent the tilt-angle scatter.

\section{Results} \label{sec:displaymath}

\begin{figure*}
   \centering
   \includegraphics[bb=25 365 550 785, width=0.75\hsize]{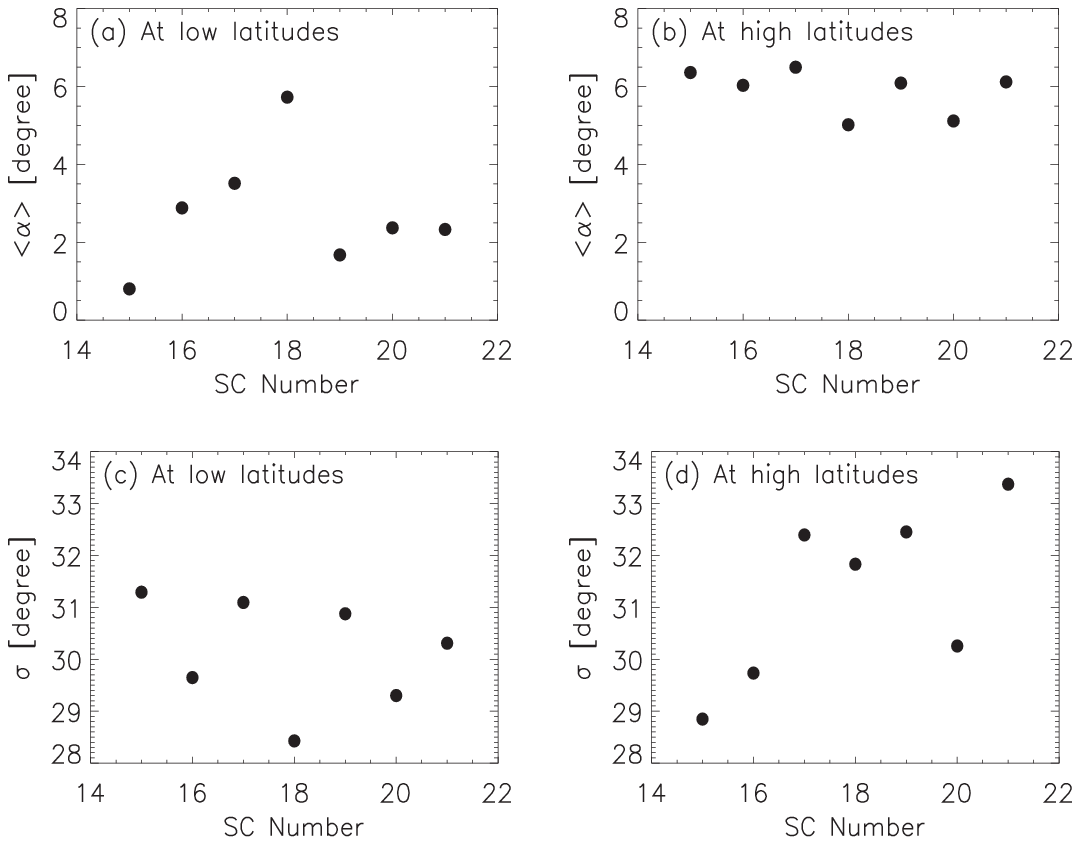}
      \caption{Upper panels: the mean tilt angles ($\langle\alpha\rangle$) at low (a) and high (b) latitudes from SCs 15 to 21. Lower panels: the standard deviations of the tilt angles ($\sigma$) at low (c) and high (d) latitudes from SCs 15 to 21.}
         \label{FigVibStab}
   \end{figure*}

\begin{figure*}
   \centering
   \includegraphics[bb=25 550 555 755, width=0.75\hsize]{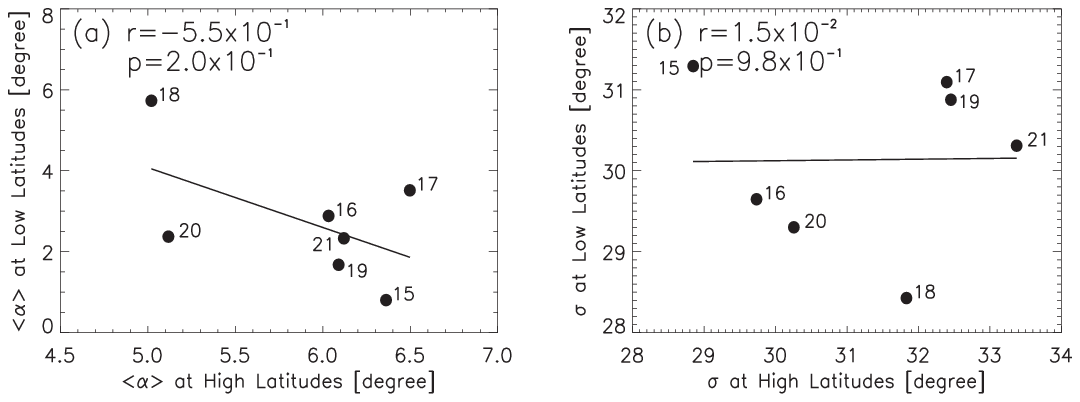}
      \caption{Panel (a): the mean tilt angle at low latitudes vs. the mean tilt angle at high latitudes. Panel (b): the standard deviation of the tilt angles at low latitudes vs. the standard deviation of the tilt angles at high latitudes. The solid lines show the respective linear fits. The correlation coefficient and the probability that the correlation is due to chance can be found in each panel.}
         \label{FigVibStab}
   \end{figure*}

\begin{table*}
 \centering
 \begin{minipage}{1.0\textwidth}
  \caption{The correlation coefficients of the mean tilt angle ($\langle\alpha\rangle$) and the standard deviation of the tilt angles ($\sigma$) at low latitudes with those at high latitudes, respectively.}
  \begin{tabular}{ccccc}
  \hline
  \hline
 & \multicolumn{2}{c}{$\langle\alpha\rangle$ at high latitudes} & \multicolumn{2}{c}{$\sigma$ at high latitudes} \\
          & r & p & r & p \\
\hline
$\langle\alpha\rangle$ at low latitudes & $-5.5\times10^{-1}$  & $2.0\times10^{-1}$ & -                   & -                \\
\hline
$\sigma$ at low latitudes               & -                    & -                  & $1.5\times10^{-2}$  & $9.8\times10^{-1}$ \\
\hline
\hline
\end{tabular}
\end{minipage}
\end{table*}

Figure 3 shows the mean tilt angles and the standard deviations of the tilt angles at low and high latitudes from SCs 15 to 21. We can observe that the main trend of the mean tilt angles (the standard deviations of the tilt angles) at low latitudes is quite different from that at high latitudes. The correlation coefficient between the mean tilt angles (the standard deviations of the tilt angles) at low and high latitudes and the probability that the correlation is due to chance are calculated and shown in Figure 4 and Table 1. A probability-value of $1.0\times10^{-1}$ or lower indicate statistical significance, which means that the correlation should be considered to be statistically significant and not due to random fluctuation \citep{gao24}. Based on the correlation coefficient and probability, the conclusion drawn is that the correlation between the mean tilt angles (the standard deviations of the tilt angles) at low and high latitudes is statistically insignificant.

\begin{figure*}
   \centering
   \includegraphics[bb=25 300 555 805, width=0.75\hsize]{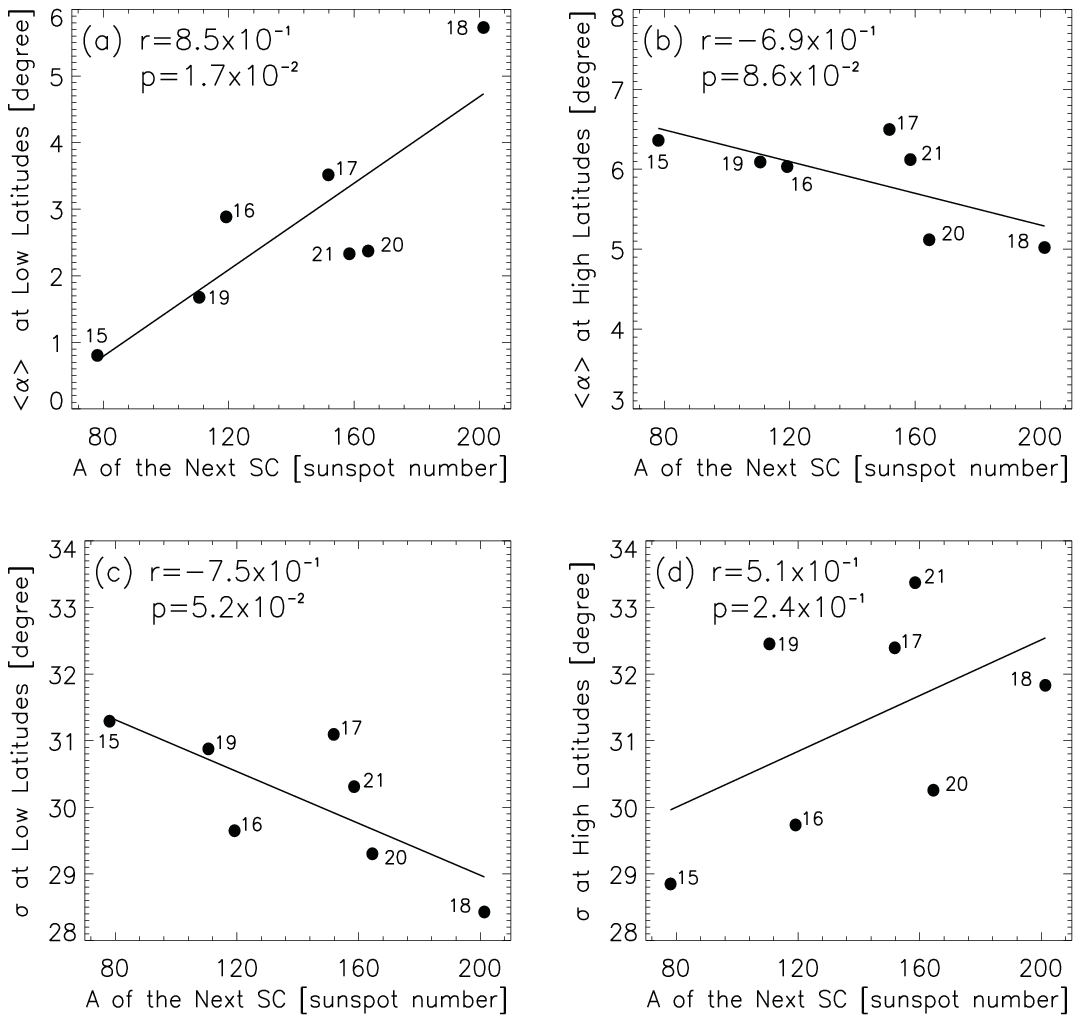}
      \caption{Panels (a)-(b): the mean tilt angles at low and high latitudes vs. the amplitude of the next SC, respectively. Panels (c)-(d): the standard deviations of the tilt angles at low and high latitudes vs. the amplitude of the next SC, respectively. The solid lines show the respective linear fits. The correlation coefficient and probability can be found in each panel.}
         \label{FigVibStab}
   \end{figure*}

\begin{table*}
 \centering
 \begin{minipage}{1.0\textwidth}
  \caption{The correlation coefficients of the mean tilt angles and the standard deviations of the tilt angles at low and high latitudes with the amplitudes of the next and same SCs.}
  \begin{tabular}{ccccc}
  \hline
  \hline
 & \multicolumn{2}{c}{Amplitude of the next SC} & \multicolumn{2}{c}{Amplitude of the same SC} \\
          & r & p & r & p \\
\hline
$\langle\alpha\rangle$ at low latitudes  & $8.5\times10^{-1}$  & $1.7\times10^{-2}$ & $3.5\times10^{-2}$  & $9.4\times10^{-1}$ \\
$\langle\alpha\rangle$ at high latitudes & $-6.9\times10^{-1}$ & $8.6\times10^{-2}$ & $-5.0\times10^{-2}$ & $9.2\times10^{-1}$ \\
\hline
$\sigma$ at low latitudes                & $-7.5\times10^{-1}$ & $5.2\times10^{-2}$ & $9.2\times10^{-2}$ & $8.5\times10^{-1}$ \\
$\sigma$ at high latitudes               & $5.1\times10^{-1}$  & $2.4\times10^{-1}$ & $7.6\times10^{-1}$  & $4.9\times10^{-2}$ \\
\hline
\hline
\end{tabular}
\end{minipage}
\end{table*}

Next, we investigate the relationships of the mean tilt angles and the standard deviations of the tilt angles at low and high latitudes with the amplitude of the next SC, which are shown in Figure 5.
The correlation coefficients and probabilities can be seen in Figure 5 and Table 2.
The mean tilt angle at low latitudes has a significant positive correlation with the amplitude of the next SC, with a correlation coefficient of $r=8.5\times10^{-1}$ at a 98.3\% confidence level.
However, the mean tilt angle at high latitudes exhibits a significant anticorrelation with the amplitude of the next SC, $r=-6.9\times10^{-1}$ at a 91.4\% confidence level.
The anticorrelation between the standard deviation of the tilt angles at low latitudes and the amplitude of the next SC is statistically significant ($r=-7.5\times10^{-1}$ at a 94.8\% confidence level), while the correlation of the standard deviation of the tilt angles at high latitudes with the amplitude of the next SC is statistically insignificant.

\begin{figure*}
   \centering
   \includegraphics[bb=25 300 555 805, width=0.75\hsize]{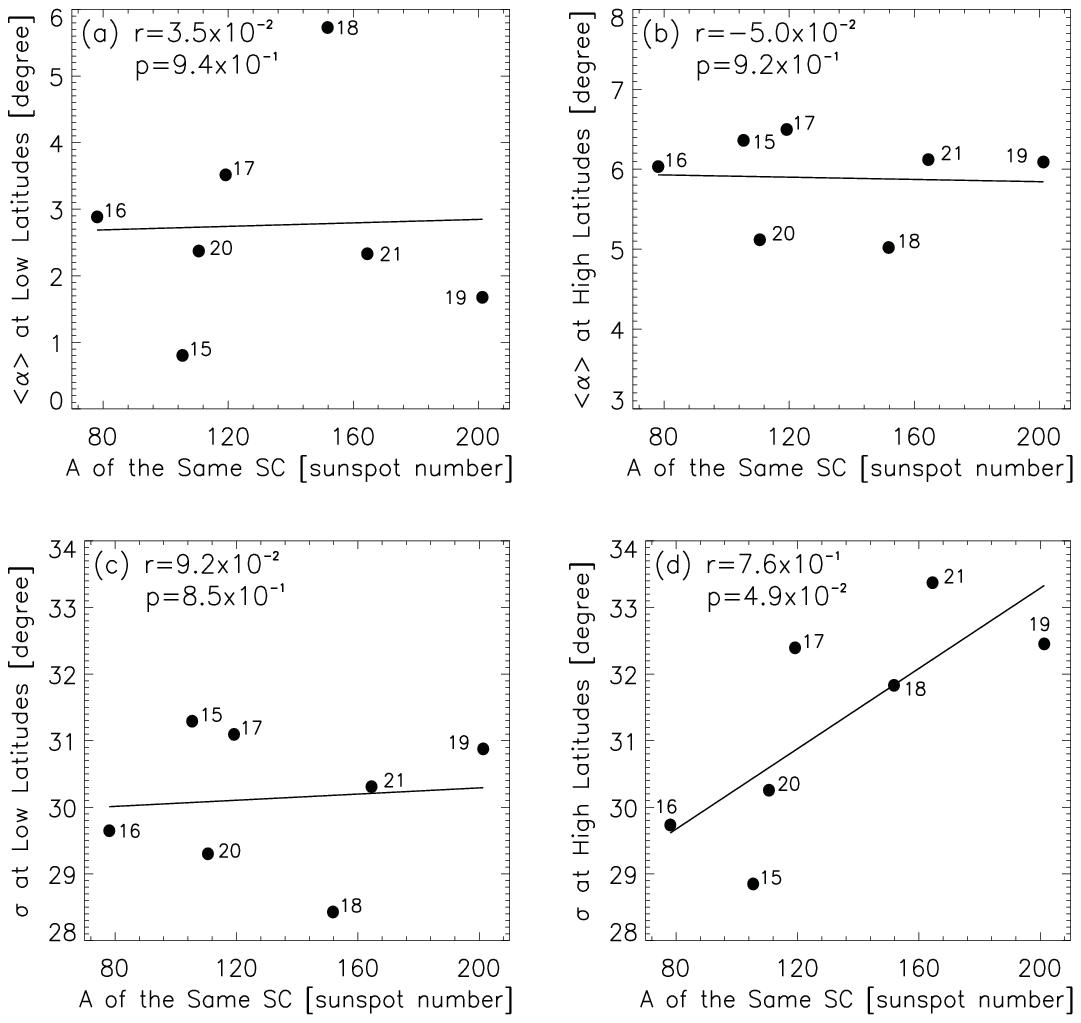}
      \caption{Panels (a)-(b): the mean tilt angles at low and high latitudes vs. the amplitude of the same SC, respectively. Panels (c)-(d): the standard deviations of the tilt angles at low and high latitudes vs. the amplitude of the same SC, respectively. The solid lines show the respective linear fits. The correlation coefficient and probability can be found in each panel.}
         \label{FigVibStab}
   \end{figure*}

Finally, we investigate the relationships of the mean tilt angles and the standard deviations of the tilt angles at low and high latitudes with the amplitude of the same SC (Figure 6 and Table 2). The correlations or anticorrelations of the mean tilt angles at low and high latitudes and the standard deviation of the tilt angles at low latitudes with the amplitude of the same SC are statistically insignificant. The standard deviation of the tilt angles at high latitudes shows a significant positive correlation with the amplitude of the same SC, $r = 7.6\times10^{-1}$ at a 95.1\% confidence level.

\section{Concluding discussion} \label{sec:highlight}

Based on the data from the KK observatory, we investigate the relationships of the mean tilt angles and the tilt-angle scatters (the standard deviations of the tilt angles) at low and high latitudes with the amplitude of the next/same SC.
The main findings of our analysis are summarized in the following two points.

\begin{itemize}

\item The mean tilt angle at low latitudes has a significant positive correlation with the amplitude of the next SC, however the mean tilt angle at high latitudes shows a significant anticorrelation with the amplitude of the next SC.

\item The tilt-angle scatter at low latitudes exhibits a significant anticorrelation with the amplitude of the next SC, while the tilt-angle scatter at high latitudes has a significant positive correlation with the amplitude of the same SC.

\end{itemize}

In Parker's dynamo model, the turbulence in the solar convection zone is a crucial factor in the generation of the poloidal magnetic field \citep{parker55} and considered to be the source of the tilt-angle scatter around the mean \citep{howard91,longcope96,weber11}.
Our result --- the significant anticorrelation of the tilt-angle scatter at low latitudes with the amplitude of the next SC --- is roughly consistent with the significant anticorrelation of the tilt-angle scatter during the declining phase with the amplitude of the next SC \citep{gao24}, because about 90\% of SGs at low latitudes are observed during the declining phase. From SCs 15 to 21, the number of SGs at high latitudes before the time of solar maximum is 4451, which is about 64\% of that (7000) during the whole extent of SCs in the KK database (Figure 2).
In this study, we find a statistically significant positive correlation of the tilt-angle scatter at high latitudes with the amplitude of the same SC. \textbf{The result means that, during a given SC, the stronger the solar activity, the stronger the turbulence in the solar convection zone at high latitudes. However, there is no correlation between the tilt-angle scatter at high latitudes and the amplitude of the next SC, which suggest that the turbulence in the solar convection zone at high latitudes does not lead to a significant change in the strength of the poloidal field at solar minimum.}

In Babcock-Leighton dynamo model, the tilt angle of SG plays a central role in the conversion of the toroidal magnetic field to the poloidal magnetic field \citep{babcock61,leighton69}. And the SGs with large tilt angles and the SGs emerging at low latitudes are more efficient in contributing to the poloidal field \citep{baumann04,jiang14a,jiang14b,jiang15,petrovay20,charbonneau20,charbonneau23,biswas23}.
The mean tilt angle at low latitudes is positive correlated with the amplitude of the next SC, consistent with Babcock-Leighton dynamo model.
However, we also find that there is a significant anticorrelation between the mean tilt angle at high latitudes and the amplitude of the next SC.
It suggests that the tilt angles of SGs at high latitudes also can significantly impact the evolution of the poloidal field.
These results lead us to the conclusion that the mean tilt angles of SGs at low and high latitudes play different roles in contributing to the poloidal field.
The statistically significant positive correlation of the mean tilt angle at low latitudes with the amplitude of the next SC and
the statistically significant anticorrelation of the mean tilt angle at high latitudes with the amplitude of the next SC \textbf{should} be the reason why there are controversial observational evidences about
the SC-dependence of the tilt angles of SGs at all latitudes \citep{dasiespuig10,tlatova18}.

Our results provide a new perspective for the better understanding of the mechanism of poloidal field generation, which is complicated and still unclear at present.
Nonetheless, it is yet to be totally understood how the tilt angles of SGs at low and high latitudes play different roles in contributing to the poloidal field and deciding the next SC amplitude.
Further research is needed to gain more insight into the mechanism of poloidal field generation through numerical simulations and data analyses in future.

\acknowledgments
The authors thank the reviewer very much for the careful reading and the constructive comments that improved the original version of the manuscript.
This work is supported by the Yunnan Key Laboratory of Solar Physics and Space Science (grant Nos. 202205AG070009), and the Chinese Academy of Sciences.

\end{document}